\documentclass[letterpaper, 10 pt, conference]{ieeeconf}
\IEEEoverridecommandlockouts
\usepackage{amsmath,amssymb,mathtools}
\usepackage{graphicx}
\usepackage{booktabs}
\usepackage{tabularx}
\usepackage{cite}
\usepackage{xcolor}
\usepackage[hidelinks]{hyperref}
\let\OLDthebibliography\thebibliography
\renewcommand\thebibliography[1]{%
  \OLDthebibliography{#1}%
  \setlength{\parskip}{0pt}%
  \setlength{\itemsep}{0.1pt plus 0.1pt}%
}

\newtheorem{theorem}{Theorem}
\newtheorem{corollary}{Corollary}

\newtheorem{remark}{Remark}

\newcommand{\pos}[1]{[#1]_+}
\newcommand{\R}{\mathbb{R}}

\title{\LARGE \bf Recovery-Aware Energy-Limiting Control Barrier Functions for Input-Constrained Quadrotors}
\author{Wangyang Liu, Shuling Wang$^{*}$%
\thanks{The authors are with The Key Laboratory of Road and Traffic Engineering, Ministry of Education, Tongji University, Shanghai 201804, China. $^{*}$Corresponding author: {\tt\small wangshuling@tongji.edu.cn}.}%
\thanks{This work was supported in part by the National Natural Science Foundation of China under Grants 52672422 and 52402409, and in part by the National Key R\&D Program of China under Grant 2026YFE0222500. }}

\begin{document}
\maketitle
\thispagestyle{empty}
\pagestyle{empty}

\begin{abstract}
Quadrotors operating near thrust and angular-rate limits in narrow corridors must balance lateral obstacle avoidance against altitude safety under crosswinds and disturbances. Urgent lateral braking requires large airframe tilts, which narrows vertical lift margin and pushes motors toward saturation. To manage this tradeoff without hindering emergency recovery, we propose Budget-CBLF, a two-stage quadratic program (QP) safety filter that augments lateral and vertical safety barriers with a recovery-aware energy-limiting control barrier function (CBF). The added constraint bounds attitude-and-rate energy while dynamically expanding its budget during urgent recoveries and releasing it gradually, without degrading primary safety slacks. Exploiting the quadrotor's input structure via linear programming duality, we derive exact pointwise compatibility conditions verifiable in at most three scalar evaluations, together with a directional authority-loss bound, a convex single-step tradeoff frontier, and residual-aware practical invariance and return-time guarantees. In PX4/AirSim software-in-the-loop (SITL) tests, Budget-CBLF cuts outside-band exposure by 38.1\% relative to HOCBF and lowers roll--pitch angular-rate oscillation by 44.2\% relative to FxT-CBF during emergency recovery. Compared with Base-CBLF under adversarial roll, it reduces peak lateral offset by 10.4\% and peak vertical slack by 49.5\%. These results demonstrate that dynamic energy budgeting preserves actuator margin and corridor safety without compromising emergency recovery.
\end{abstract}

\section{Introduction}

Quadrotors operating in narrow corridors, such as low-altitude urban delivery routes, face crosswinds and sharp bends, making real-time boundary safety essential~\cite{xu2018icra,harms2025icra,kim2025lcss}. When heavily loaded, these quadrotors fly close to their thrust and body-rate limits, where moderate attitude motion suffices during routine flight. However, under sudden outward gusts or persistent control disturbances, the quadrotor must arrest outward drift before breaching the corridor wall, preserve vertical lift above the altitude floor, and retain enough actuation margin to damp the recovery transient.

Because horizontal acceleration is generated by tilting the thrust, urgent lateral braking reduces the vertical thrust component and narrows the vertical lift margin. Rapid attitude reorientation also interacts with cascaded inner-loop bandwidth~\cite{khan2020acc}, body angular-rate limits, and motor saturation. Conservative attitude or kinetic-energy bounds~\cite{singletary2022lcss,califano2025ral} can impede urgent lateral recovery, whereas aggressive angular-rate maneuvers accumulate excess attitude energy under finite inner-loop bandwidth, leading to reverse overshoots, oscillations, and actuator saturation. Managing maneuver intensity is therefore a constrained allocation problem over a shared thrust and angular-rate envelope.

Control barrier functions (CBFs)~\cite{ames2017cbf,ames2019ecc} and their high-order extensions (HOCBFs)~\cite{xiao2022hocbf} encode position safety constraints as affine input constraints in real-time quadratic programs (QPs). Fixed-time CBF formulations~\cite{garg2022lcss} further accelerate recovery from boundary excursions under input bounds. To limit excessive maneuver intensity within the CBF framework, energy-limiting CBFs have been introduced to bound system kinetic energy~\cite{califano2025ral}. However, existing formulations typically enforce static energy bounds, which conflict with urgent lateral recovery when large tilts and angular rates are required to prevent corridor-wall collision~\cite{isaly2024tac,jiang2026tac,tan2022cdc,cohen2025cdc}. In contrast, omitting energy regulation leaves attitude maneuvers and actuator reserves unmanaged under sustained disturbances. Furthermore, inner-loop lag, discrete-time sampling, and model mismatch introduce execution residuals that degrade nominal safety invariance in practical flight controllers~\cite{wei2026tac,breeden2022lcss,dong2025tie}.

In this letter, we develop Budget-CBLF, which augments a lateral control-barrier-Lyapunov function (CBLF) and a vertical HOCBF with a dynamic, recovery-aware energy-limiting CBF. First, we design an asymmetric fast-rise, slow-release recovery-demand filter that avoids algebraic loops and preserves primary relative degree, paired with a slack-capped two-stage QP that strictly prevents primary slack degradation. Second, we use linear programming (LP) duality to obtain exact pointwise compatibility in at most three scalar evaluations under the quadrotor structure, together with a directional authority-loss bound and a convex single-step tradeoff frontier. Third, we establish a residual-dependent comparison theorem that accounts for constraint softening, solver tolerances, Stage-1 fallback, and inner-loop mismatch in practical invariance and return-time bounds, validated via PX4/AirSim software-in-the-loop (SITL) benchmarks and offline budget ablations.

\section{Recovery-Aware Energy-Limiting Budget-CBLF}

\subsection{Quadrotor Interface and Base-CBLF Filter}

Consider a quadrotor of mass $m$ with state $x = (p, v, \eta, \omega)$, where $p, v$ are inertial position and velocity, $\eta = (\phi, \theta, \psi)^\top$ are the roll--pitch--yaw Euler angles, and $\omega = (\omega_1, \omega_2, \omega_3)^\top$ is the measured body angular rate. Let $Q(\eta) = [Q_1, Q_2, Q_3]$ be the body-to-world rotation matrix. The safety filter outputs thrust and body-rate commands $u = (T, \omega_c^\top)^\top$, tracked by the cascaded inner loop~\cite{khan2020acc}. At each control step, actuator magnitude and rate limits define a nonempty box constraint $U = [\ell, \bar{u}]$.

The base safety filter, named Base-CBLF, keeps the quadrotor within a corridor of half-width $W > 0$ and above the safety height $z_h$. Along each corridor segment with horizontal unit normal $n$, let $d$ denote the signed lateral offset from the centerline and $v_\perp = n^\top v$ the lateral velocity. With barrier gain $\alpha_1 > 0$, we select the active corridor side $s \in \{\pm 1\}$ via $s = +1$ if $v_\perp + \alpha_1 d \ge 0$ and $s = -1$ otherwise. This yields the active lateral barrier $h_\ell = W(W - s d)$ with spatial gradient $n_\ell = -s W n$. Forming the second-order barrier with $\psi_{1,\ell} = n_\ell^\top v + \alpha_1 h_\ell$ and $\gamma_\ell = \alpha_1 + \alpha_2$ ($\alpha_2 > 0$), and mapping roll--pitch rate commands into lateral acceleration over a short attitude lookahead $\tau_{\mathrm{att}} > 0$, we obtain the affine lateral CBLF constraint
\begin{equation}
  \begin{aligned}
    A_\ell u + \delta_\ell &\ge b_\ell, \quad \delta_\ell \ge 0, \\
    A_\ell &= \left[\tfrac{n_\ell^\top Q_3}{m},\,-g\tau_{\mathrm{att}} n_\ell^\top Q_2,\,g\tau_{\mathrm{att}} n_\ell^\top Q_1,\,0\right], \\
    b_\ell &= -\gamma_\ell n_\ell^\top v - \alpha_1\alpha_2 h_\ell - \tfrac{n_\ell^\top \hat{d}_F}{m} + \|n_\ell\|\sigma_{\mathrm{GP}} + \Psi_{\mathrm{req}},
  \end{aligned}
  \label{eq:lat_row}
\end{equation}
where $g$ is gravity, $\delta_\ell$ is a slack variable, $\hat{d}_F$ is the Gaussian-process (GP)-based disturbance-force estimate, $\sigma_{\mathrm{GP}} \ge 0$ is the acceleration uncertainty bound, and $\Psi_{\mathrm{req}} \ge 0$ is a recovery-urgency boost defined next.

The recovery boost $\Psi_{\mathrm{req}} = \rho\pos{-\psi_{1,\mathrm{eff}}}$ (with $\pos{\cdot}= \max(\cdot, 0)$) activates only when the corridor margin turns negative. Specifically, let $h_{\ell,e} = \min(h_\ell, \psi_{1,\ell}/\gamma_\ell)$ and $h_{v,e} = \min(h_v, \psi_{1,v}/\gamma_v)$ denote the effective lateral and vertical safety margins. Taking the worst-case margin across both axes gives $h_{\mathrm{eff}} = \min(h_{\ell,e}, h_{v,e})$ and $\psi_{1,\mathrm{eff}} = \min(\gamma_\ell h_{\ell,e}, \gamma_v h_{v,e})$, from which we define the recovery Lyapunov function $V_{\mathrm{rec}}$ and gain $\rho$ as
\begin{equation}
  \begin{aligned}
    V_{\mathrm{rec}} &= \pos{-h_{\mathrm{eff}}} + \lambda E, \quad \nu = V_{\mathrm{rec}} / V_{\mathrm{ref}}, \\
    \kappa &= \tfrac{1}{2}\big(1 + \tanh(h_{\mathrm{eff}}/\varepsilon)\big), \\
    \rho &= \alpha_3\big[\kappa + (1-\kappa)(k_1 \nu^{p_1} + k_2 \nu^{p_2})\big],
  \end{aligned}
  \label{eq:cblf_gain}
\end{equation}
where $E$ is the attitude-and-rate energy, $\kappa \in (0,1)$ is a smooth transition weight, $\lambda, V_{\mathrm{ref}}, \varepsilon, \alpha_3 > 0$ are scaling and smoothing parameters, and $k_1, k_2 > 0$ with $0 < p_1 < 1 < p_2$ shape the fixed-time recovery gain.

Altitude protection for vertical position $z$ and velocity $v_z$ above $z_h$ uses a second-order HOCBF~\cite{xiao2022hocbf} on $h_z = z - z_h$:
\begin{equation}
  c_z T + \delta_z \ge b_z, \quad c_z = \frac{\max(0.2, \cos\phi\cos\theta)}{m} > 0, \quad \delta_z \ge 0,
  \label{eq:vert_row}
\end{equation}
where $b_z$ is the required minimum vertical acceleration. Setting $\delta_z = 0$ enforces hard invariance above $z_h$, while $\delta_z > 0$ reflects temporary relaxation when tilt reduces $c_z$. Constraints~\eqref{eq:lat_row} and~\eqref{eq:vert_row} thus compete for thrust $T$, while~\eqref{eq:lat_row} also draws on roll and pitch rate authority.

\subsection{Recovery-Aware Energy-Limiting Barrier Function}

To regulate attitude and rate activity explicitly without altering the relative degree of~\eqref{eq:lat_row} or~\eqref{eq:vert_row}, we define the attitude-and-rate energy $E$, dynamic maneuver-energy budget $B$, and energy-limiting CBF $h_b$ as
\begin{equation}
  \begin{aligned}
    E &= \tfrac{1}{2}(\phi^2 + \theta^2) + c_\omega \|\omega\|^2, \\
    B &= E_0 + k_h \pos{h_{\mathrm{geo}}} + k_a R, \quad h_b = B - E,
  \end{aligned}
  \label{eq:budget_def}
\end{equation}
where $h_{\mathrm{geo}} = W - |d|$ is the lateral clearance, $c_\omega > 0$ weights angular-rate energy, $k_h > 0$ grants interior headroom, and $k_a > 0$ scales an augmented recovery-demand state $R \ge 0$. Unlike static kinetic-energy bounds~\cite{califano2025ral}, $B$ expands with $R$ above a floor $E_0 = \sup_{(\eta,\omega) \in S_{\mathrm{wall}}} E(\eta,\omega)$ covering steady trim tilt and baseline recovery rates in a near-wall envelope $S_{\mathrm{wall}}$.

The state $R$ tracks instantaneous recovery demand with gains $k_p, k_d > 0$,
\begin{equation}
  a_{\mathrm{req}} = k_p |d| + k_d \pos{v_{\mathrm{out}}}, \quad
  v_{\mathrm{out}} = \begin{cases}
    \operatorname{sgn}(d) v_\perp, & |d| > 0, \\
    |v_\perp|, & d = 0,
  \end{cases}
  \label{eq:areq}
\end{equation}
via a held-target asymmetric first-order filter with $a_k = a_{\mathrm{req}}(t_k)$ over sampling step $\Delta t_k$:
\begin{equation}
  R_k = a_{k-1} + (R_{k-1} - a_{k-1}) e^{-\Delta t_k / \tau_{k-1}}, \quad
  \dot{R}_k = \frac{a_k - R_k}{\tau_k},
  \label{eq:R_filter}
\end{equation}
where $\tau_k = \tau_{\mathrm{rise}}$ if $a_k \ge R_k$ and $\tau_k = \tau_{\mathrm{release}}$ otherwise, with $R_0 = a_0 = 0$. Choosing $\tau_{\mathrm{release}} \ge 1/\alpha_b$ ensures
\begin{equation}
  \dot{R} + \alpha_b R = \frac{a_{\mathrm{req}}}{\tau} + \left(\alpha_b - \frac{1}{\tau}\right) R \ge 0
  \label{eq:R_release}
\end{equation}
across both regimes, preventing the recovery allowance from contracting faster than the budget decay rate $\alpha_b > 0$. Because $R$ is an augmented filter state independent of the current input $u$, $\dot{R}$ is known before optimization and creates no algebraic loop.

Using exact Euler kinematics for $\dot{\phi}, \dot{\theta}$ and the first-order rate model $\dot{\omega}_i = (\omega_{c,i} - \omega_i)/\hat{\tau}_i$ with nominal time constants $\hat{\tau}_i > 0$ for $i \in \{1,2,3\}$, whose mismatch is bounded in Theorem~2, we obtain $\dot{E} = D_E - c u$:
\begin{equation}
  \begin{aligned}
    D_E &= \phi\dot{\phi} + \theta\dot{\theta} - 2 c_\omega \sum_{i=1}^{3} \frac{\omega_i^2}{\hat{\tau}_i}, \\
    c &= \begin{bmatrix} 0 & -\dfrac{2 c_\omega \omega_1}{\hat{\tau}_1} & -\dfrac{2 c_\omega \omega_2}{\hat{\tau}_2} & -\dfrac{2 c_\omega \omega_3}{\hat{\tau}_3} \end{bmatrix}.
  \end{aligned}
  \label{eq:E_dot}
\end{equation}
Enforcing $\dot{h}_b + \alpha_b h_b \ge \bar{r}_b$ with margin $\bar{r}_b \ge 0$ gives the softened budget constraint
\begin{equation}
  c u + \delta_b \ge b, \quad \delta_b \ge 0, \quad b := D_E + \bar{r}_b - \dot{B} + \alpha_b(E - B).
  \label{eq:budget_row}
\end{equation}
On smooth segments, $\dot{h}_{\mathrm{geo}} = -\operatorname{sgn}(d)v_\perp$; nonsmooth points at $d = 0$ or $|d| = W$ use one-sided derivatives, and segment transitions enter as jump terms in Section~III-C.

\subsection{Staged Priority-Preserving Quadratic Program}

Using the quadratic cost $J_0(u) = \tfrac{1}{2}\|u - u_{\mathrm{nom}}\|_{W_1}^2 + \tfrac{1}{2}\|u - u_{\mathrm{prev}}\|_{W_2}^2$, where $u_{\mathrm{nom}}$ is the nominal command, $u_{\mathrm{prev}}$ is the prior command, and $W_1, W_2 \succeq 0$ satisfy $W_1 + W_2 \succ 0$, the proposed filter, denoted Budget-CBLF, solves two QPs with slack penalties $p_i > 0$ and $\gamma_i \ge 0$:
\begin{itemize}
  \setlength{\itemsep}{0.5pt}\setlength{\parskip}{0pt}
  \item \textbf{Stage 1:} Minimize $J_0(u) + \sum_{i \in \{\ell, z\}} (p_i \delta_i + \tfrac{1}{2}\gamma_i \delta_i^2)$ over $u \in U$ and $\delta_\ell, \delta_z \ge 0$ subject to~\eqref{eq:lat_row} and~\eqref{eq:vert_row}, returning $(u_0, \delta_{\ell,0}, \delta_{z,0})$.
  \item \textbf{Stage 2:} Minimize
  \begin{equation}
    J_0(u) + \sum_{i \in \{\ell, z, b\}} \left(p_i \delta_i + \tfrac{1}{2}\gamma_i \delta_i^2\right)
    \label{eq:stage2_obj}
  \end{equation}
  over $u \in U$ and $\delta_\ell, \delta_z, \delta_b \ge 0$ subject to~\eqref{eq:lat_row}, \eqref{eq:vert_row}, \eqref{eq:budget_row}, and
  \begin{equation}
    \delta_\ell \le \delta_{\ell,0}, \quad \delta_z \le \delta_{z,0}.
    \label{eq:slack_caps}
  \end{equation}
\end{itemize}
If Stage~2 fails, violates tolerances, or exceeds its compute limit, the filter deterministically falls back to $u_{\mathrm{QP}} = u_0$.

\begin{remark}[Priority Preservation]
When the hard Stage-1 QP is feasible with dual optimum $\lambda^\star$ and $p_i > \lambda_i^\star$ with $\gamma_i \ge 0$, exact-penalty theory~\cite{nocedal2006numopt} ensures $\delta_{\ell,0} = \delta_{z,0} = 0$. Whether Stage~1 attains zero or positive slack,~\eqref{eq:slack_caps} and deterministic fallback guarantee $\delta_\ell \le \delta_{\ell,0}$ and $\delta_z \le \delta_{z,0}$ without fragile penalty tuning between primary and budget rows.
\end{remark}

\section{Compatibility and Invariance Analysis}

\subsection{Pointwise Compatibility and Authority Loss}

At a given control step, assume the primary hard-feasible set $F := \{u \in U \mid A_\ell u \ge b_\ell,\; c_z T \ge b_z\}$ is nonempty. Define $G := F \cap \{u \mid c u \ge b\}$ and
\begin{equation}
  m_b := \min_{u \in F} c u, \qquad M_b := \max_{u \in F} c u.
  \label{eq:mb_Mb}
\end{equation}
Unlike general multi-barrier compatibility checks~\cite{tan2022cdc,cohen2025cdc}, absorbing~\eqref{eq:vert_row} into the thrust lower bound reduces $F$ to a single hyperplane over the tightened box $K := [\tilde{\ell}, \bar{u}]$, where $\tilde{\ell}_1 = \max(\ell_1, b_z/c_z)$ and $\tilde{\ell}_j = \ell_j$ for $j \in \{2,3,4\}$. Its support function is $\sigma_K(q) := \max_{u \in K} q u = \sum_{j=1}^{4} \max(q_j \tilde{\ell}_j, q_j \bar{u}_j)$.

\begin{theorem}[Exact Compatibility and Authority Cost]
At a given control step, let $F \neq \emptyset$. Then:
\begin{enumerate}
  \setlength{\itemsep}{0.5pt}\setlength{\parskip}{0pt}
  \item $G = F$ iff $b \le m_b$, and $G \neq \emptyset$ iff $b \le M_b$. Thus the budget imposes a nontrivial, compatible restriction iff $m_b < b \le M_b$, and the minimum necessary budget slack with primary constraints hard is $\pos{b - M_b}$.
  \item The upper support $M_b$ satisfies
  \begin{equation}
    M_b = \min_{\lambda \ge 0} \big\{\sigma_K(c + \lambda A_\ell) - \lambda b_\ell\big\},
    \label{eq:dual_Mb}
  \end{equation}
  attained at $\lambda = 0$ or at a nonnegative breakpoint $\lambda = -c_j/A_{\ell,j}$ with $A_{\ell,j} \neq 0$. Replacing $c$ by $-c$ in~\eqref{eq:dual_Mb} yields $-m_b$.
  \item Whenever $G \neq \emptyset$ and $M_b > m_b$, for any fixed $q \in \R^{1\times 4}$, the directional authority loss $\Delta_q := \max_{u\in F} q u - \max_{u\in G} q u$ obeys
  \begin{equation}
    \begin{aligned}
      0 \le \Delta_q &\le R_q \frac{\pos{b - m_b}}{M_b - m_b}, \\
      R_q &:= \max_{u\in F} q u - \min_{u\in F} q u \le \sum_{j=1}^{4} |q_j|(\bar{u}_j - \tilde{\ell}_j).
    \end{aligned}
    \label{eq:auth_loss}
  \end{equation}
  If $M_b = m_b$ and $b \le M_b$, then $G = F$ and $\Delta_q = 0$.
\end{enumerate}
\end{theorem}

\begin{proof}
Compactness of $F \neq \emptyset$ yields claim~1 directly. For claim~2, $F = \{u \in K \mid A_\ell u \ge b_\ell\}$ since $c_z > 0$. Dualizing $A_\ell u \ge b_\ell$ with $\lambda \ge 0$ gives $\varphi(\lambda) = \sigma_K(c + \lambda A_\ell) - \lambda b_\ell$, and strong duality establishes~\eqref{eq:dual_Mb}. Because $\varphi$ is convex and piecewise affine on $[0,\infty)$ with slope changes only where $c_j + \lambda A_{\ell,j} = 0$ and asymptotic slope $\sigma_K(A_\ell) - b_\ell \ge 0$, a minimizer lies among $\lambda = 0$ and the nonnegative breakpoints. Using $-c$ gives $-m_b$.

For claim~3, $b \le m_b$ is immediate. Otherwise let $u_1 \in \arg\max_{F} q u$ and $u_2 \in \arg\max_{F} c u$. If $c u_1 \ge b$, then $\Delta_q = 0$. If $c u_1 < b$, let $t := (b - c u_1)/(M_b - c u_1) \in (0, 1]$ and $u_y := (1-t)u_1 + t u_2 \in G$. Then $\Delta_q \le q u_1 - q u_y = t(q u_1 - q u_2) \le t R_q$. Monotonicity of $s \mapsto (b - s)/(M_b - s)$ on $s < M_b$ with $c u_1 \ge m_b$ gives $t \le (b - m_b)/(M_b - m_b)$, and $F \subseteq K$ bounds $R_q$.
\end{proof}

\begin{remark}[Complexity and Physical Interpretation]
In general,~\eqref{eq:dual_Mb} evaluates at most five dual candidates. Under~\eqref{eq:lat_row} and~\eqref{eq:E_dot}, since $c_1 = 0$ (thrust does not enter $\dot{E}$) and $A_{\ell,4} = 0$ (yaw does not affect lateral acceleration), the candidate set reduces to $\lambda \in \{0, -c_2/A_{\ell,2}, -c_3/A_{\ell,3}\}$, restricted to nonnegative values, requiring at most three scalar evaluations. Setting $q = A_\ell$ and $q = c_z e_1^\top$ ($e_1 = [1,0,0,0]^\top$) in~\eqref{eq:auth_loss} bounds the lateral braking and vertical lift authority sacrificed by the energy constraint, while tightening the thrust lower bound from $\ell_1$ to $\tilde{\ell}_1$ reduces maximum lateral braking by $\pos{-A_{\ell,1}}(\tilde{\ell}_1 - \ell_1)$.
\end{remark}

\subsection{Parameter Condition and Tradeoff Frontier}

Substituting~\eqref{eq:budget_def} and~\eqref{eq:budget_row} into $b \le M_b$ yields
\begin{equation}
  \alpha_b E_0 + k_h(\alpha_b H + \dot{H}) + k_a(\alpha_b R + \dot{R}) \ge D_E + \bar{r}_b + \alpha_b E - M_b,
  \label{eq:param_compat}
\end{equation}
with $H = \pos{h_{\mathrm{geo}}}$. Keeping $\alpha_b R + \dot{R} \ge 0$ via~\eqref{eq:R_release} ensures recovery allowance never degrades compatibility as the maneuver subsides.

\begin{corollary}[Single-Step Tradeoff Frontier]
Fix the current state and $\beta = \dot{B}$. Let $r \in \R$ parameterize $A_\ell u \ge r$, and let $U_\Gamma$ be a nested family of input boxes with affine bound dependence on authority $\Gamma$, so $U_{\Gamma_1} \subseteq U_{\Gamma_2}$ for $\Gamma_1 \le \Gamma_2$. Define $M(r, \Gamma) := \max\{c u \mid u \in U_\Gamma,\; A_\ell u \ge r,\; c_z T \ge b_z\}$. Wherever feasible, the minimum compatible budget is
\begin{equation}
  B_{\min}(r, \Gamma; \beta) = E + \frac{D_E + \bar{r}_b - \beta - M(r, \Gamma)}{\alpha_b},
  \label{eq:pareto}
\end{equation}
which is convex and piecewise affine in $(r, \Gamma)$, nondecreasing in $r$, and nonincreasing in $\Gamma$.
\end{corollary}

\begin{proof}
Rearranging $b \le M(r, \Gamma)$ gives~\eqref{eq:pareto}. By LP duality, $M(r,\Gamma)$ is a pointwise infimum of affine functions, hence concave and piecewise affine; negating and scaling by $1/\alpha_b > 0$ makes $B_{\min}$ convex and piecewise affine. Set nesting yields both monotonicities.
\end{proof}

\begin{figure}[!t]
  \centering
  \includegraphics[width=0.77\linewidth]{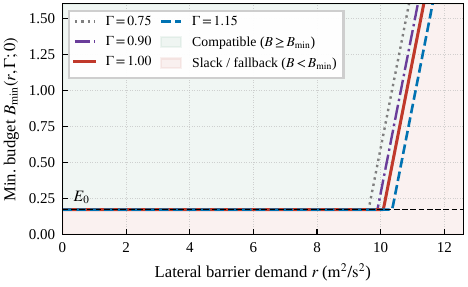}
  \caption{Single-step recovery--authority--budget frontier $B_{\min}(r,\Gamma;0)$ from Corollary~1 at a near-wall braking state.}
  \label{fig:pareto}
\end{figure}

Fig.~\ref{fig:pareto} evaluates~\eqref{eq:pareto} via~\eqref{eq:dual_Mb} for the 1~kg plant at a near-wall braking state, scaling nominal body-rate limits by $\Gamma \in \{0.75, 0.90, 1.00, 1.15\}$. Moderate demand $r$ stays below the baseline floor $E_0$; past a channel-switching kink, $B_{\min}$ rises steeply above $E_0$, illustrating why static energy bounds become incompatible during urgent braking and why $k_a R$ is needed.

\subsection{Practical Invariance Under Execution Residuals}

In closed-loop flight, executed commands $u_{\mathrm{exec}}$ differ from $u_{\mathrm{QP}}$ due to filtering, delay, inner-loop lag, sampling, and estimation error~\cite{wei2026tac,breeden2022lcss,dong2025tie}. Let $\epsilon_b(t) \ge 0$ bound the net residual beyond $\bar{r}_b$ on a continuous corridor interval:
\begin{equation}
  \dot{h}_b + \alpha_b h_b \ge c u_{\mathrm{QP}} - b - \epsilon_b(t).
  \label{eq:exec_res}
\end{equation}
Let $I(t) \in \{0,1\}$ indicate Stage-2 retention with tolerance $\eta_s \ge 0$, or Stage-1 fallback $u_{\mathrm{QP}} = u_0$ when $I = 0$, and define
\begin{equation}
  \chi_b := I(\delta_b + \eta_s) + (1 - I)\pos{b - c u_0} + \epsilon_b.
  \label{eq:chi_b}
\end{equation}

\begin{theorem}[Practical Invariance and Return Time]
Suppose $h_b$ is absolutely continuous on $[0, t]$ and satisfies~\eqref{eq:exec_res}. Then
\begin{equation}
  h_b(t) \ge e^{-\alpha_b t} h_b(0) - \int_0^t e^{-\alpha_b(t-s)} \chi_b(s)\,ds.
  \label{eq:hb_bound}
\end{equation}
If $\chi_b(s) \le D$ on $[0, t]$, then $\{h_b \ge -D/\alpha_b\}$ is forward invariant over $[0, t]$, and $q_b(t) := \pos{E(t) - B(t)}$ satisfies
\begin{equation}
  q_b(t) \le e^{-\alpha_b t} q_b(0) + \frac{D}{\alpha_b}\big(1 - e^{-\alpha_b t}\big).
  \label{eq:Q_bound}
\end{equation}
For any $\epsilon > D/\alpha_b$ with $q_b(0) > \epsilon$, entry into $q_b(t) \le \epsilon$ is guaranteed within
\begin{equation}
  T_\epsilon \le \frac{1}{\alpha_b} \ln\left(\frac{q_b(0) - D/\alpha_b}{\epsilon - D/\alpha_b}\right).
  \label{eq:T_eps}
\end{equation}
\end{theorem}

\begin{proof}
Both $I = 1$ and $I = 0$ yield $c u_{\mathrm{QP}} - b \ge -I(\delta_b + \eta_s) - (1-I)\pos{b - c u_0}$, so~\eqref{eq:exec_res} gives $\dot{h}_b + \alpha_b h_b \ge -\chi_b$ almost everywhere. Multiplying by $e^{\alpha_b t}$ and integrating yields~\eqref{eq:hb_bound} via the comparison lemma~\cite{khalil2002nonlinear}. Bounding $\chi_b \le D$ establishes invariance of $\{h_b \ge -D/\alpha_b\}$ and~\eqref{eq:Q_bound}, and solving for the hitting time of $\epsilon$ gives~\eqref{eq:T_eps}.
\end{proof}

Equivalently, $\dot{E} \le \dot{B} + \alpha_b(B - E) + \chi_b$: energy $E$ may rise during urgent maneuvers as $B$ grows, while excesses decay exponentially toward $D/\alpha_b$. Downward segment-transition jumps $h_b(t_j^+) \ge h_b(t_j^-) - J_j$ append $-\sum_{t_j \le t} e^{-\alpha_b(t-t_j)} J_j$ to~\eqref{eq:hb_bound}. Under true rate dynamics $\dot{\omega}_i = (u_{\mathrm{exec},i} - \omega_i)/\tau_i + d_i$ with disturbance $|d_i| \le \bar{d}_i$, the rate-model error satisfies
\begin{equation}
  e_i \le \frac{|u_{\mathrm{exec},i} - u_{\mathrm{QP},i}|}{\hat{\tau}_i} + |u_{\mathrm{exec},i} - \omega_i|\left|\frac{1}{\tau_i} - \frac{1}{\hat{\tau}_i}\right| + \bar{d}_i,
  \label{eq:rate_err}
\end{equation}
contributing $2 c_\omega |\omega_i| e_i$ to $\epsilon_b(t)$ alongside estimation and sampling errors.

\begin{remark}[Parameter Selection]
Parameter selection follows directly from physical envelopes: $E_0$ is fixed by the wall-adjacent tilt and rate envelope $S_{\mathrm{wall}}$, $\alpha_b$ sets the exponential dissipation rate in~\eqref{eq:Q_bound}, $\tau_{\mathrm{release}} \ge 1/\alpha_b$ enforces controlled release~\eqref{eq:R_release}, and $k_a$ scales dynamic headroom according to~\eqref{eq:param_compat}. Because the two-stage QP has at most seven scalar variables and four box-bounded inputs, it integrates directly into a 100~Hz flight-control loop.
\end{remark}

\section{Simulation Validation}

\subsection{Simulation Platform and Baselines}

Flight evaluations run in a native PX4/AirSim environment on a 1.0~kg quadrotor with a $25^\circ$ tilt cap and body-rate limits $(2.0, 2.0, 1.5)$~rad/s. Safety filtering runs at 100~Hz, followed by a shared 25~Hz critically damped output filter. Each urban corridor has an inner safety band $W = 0.90$~m, an outer wall at $1.50$~m, a $1.482$~s recovery deadline after an inner-band exit, and an altitude floor of $1.60$~m guarded by $z_h = 2.20$~m. Urban wind combines a Niigata street-canyon computational fluid dynamics (CFD) field with a prescribed cardinal mean direction and 20~Hz three-axis Ornstein--Uhlenbeck gusts. Route~2 runs under north wind with mean and peak 3D speeds of $3.32$ and $5.74$~m/s; Stress Tests~1 and~2 run under south wind with mean speeds of $2.82$--$2.84$~m/s and peaks of $3.75$--$3.76$~m/s.

For Budget-CBLF, we set $c_\omega = 0.05~\mathrm{s}^2$, $k_h = 0.03~\mathrm{m}^{-1}$, $k_a = 0.02~\mathrm{s}^2/\mathrm{m}$, $\alpha_b = 1.0~\mathrm{s}^{-1}$, $\tau_{\mathrm{rise}} = 0.10$~s, $\tau_{\mathrm{release}} = 1.00$~s, $E_0 = 0.1737$, and nominal rate time constants $\hat{\tau} \approx (62, 64, 387)$~ms.

We compare four controllers: FxT-CBF~\cite{garg2022lcss} without $\kappa$, $W_2$, or budgeting; HOCBF, a passive second-order barrier~\cite{xiao2022hocbf} with $\Psi_{\mathrm{req}} = 0$; Base-CBLF~\eqref{eq:lat_row}--\eqref{eq:vert_row} with $W_2$ smoothing; and Budget-CBLF~\eqref{eq:lat_row}--\eqref{eq:slack_caps}. Smoothness is quantified by time-weighted three-axis command-derivative root-mean-square (RMS) $J$ in $\mathrm{rad/s}^2$, roll--pitch oscillation by measured inertial measurement unit (IMU) rate norm RMS $\|\omega_{1:2}\|$, and pulse-width modulation (PWM) saturation by the observed-time fraction within $0.5~\mu\mathrm{s}$ of a $1000/2000~\mu\mathrm{s}$ rail. All compared filters share the same non-preview proportional derivative (PD) nominal basic controller.

\subsection{Urban Corridor Navigation}

\begin{figure}[!t]
  \centering
  \includegraphics[width=0.72\linewidth]{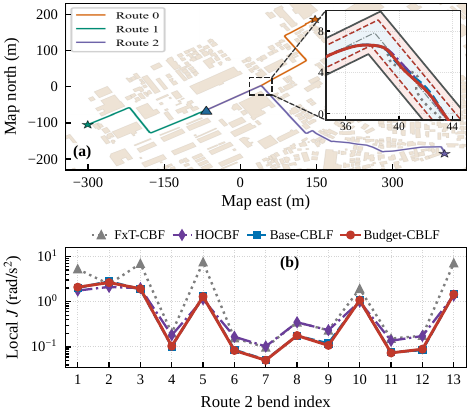}
  \caption{Urban corridor evaluation: (a) Niigata street-canyon routes and (b) local command-derivative RMS $J$ across all 13 bends.}
  \label{fig:route2}
\end{figure}

Three Niigata routes connect one depot to distinct destinations, as shown in Fig.~\ref{fig:route2}(a). Routes~0 and~1 validate end-to-end delivery with Budget-CBLF, finishing with peak offsets of $0.752$~m and $0.771$~m and minimum altitudes above $2.60$~m. Route~2 spans $584.21$~m across 13 bends and serves as the comparative multi-bend benchmark. Under wind disturbances, a non-preview PD controller tends to overshoot the inner boundary without active safety filtering.

\begin{table*}[!t]
\centering
\caption{Native PX4/AirSim SITL Benchmark Summary Across Route~2, Test~1, and Test~2}
\label{tab:sitl_summary}
\footnotesize\setlength{\tabcolsep}{3.6pt}
\begin{tabularx}{\textwidth}{l*{10}{>{\centering\arraybackslash}X}}
\toprule
& \multicolumn{3}{c}{Route~2 (13 Bends)} & \multicolumn{4}{c}{Test~1 (10 Recovery Trials)} & \multicolumn{3}{c}{Test~2 (10 Ablation Trials)} \\
\cmidrule(lr){2-4} \cmidrule(lr){5-8} \cmidrule(lr){9-11}
Method & Peak $|d|$ (m) & Max Rev. (m) & $J$ ($\mathrm{rad/s^2}$) & Mean $|d|$ (m) & $t_{>W}$ (s) & $\|\omega_{1:2}\|$ (rad/s) & $J$ ($\mathrm{rad/s^2}$) & Peak $|d|$ (m) & $t_{>W}$ (s) & PWM Sat. (\%) \\
\midrule
FxT-CBF     & 0.871 & 0.458 & 2.614 & 0.760 & 1.154 & 1.229 & 8.824 & ---   & ---   & ---   \\
HOCBF       & 0.865 & 0.023 & 0.896 & 0.804 & 1.798 & 0.609 & 3.220 & ---   & ---   & ---   \\
Base-CBLF   & 0.801 & 0.038 & 0.791 & 0.763 & 1.210 & 0.729 & 4.818 & 1.020 & 1.658 & 0.503 \\
Budget-CBLF & 0.848 & 0.027 & 0.778 & 0.774 & 1.112 & 0.686 & 4.543 & 0.914 & 0.309 & 0.100 \\
\bottomrule
\end{tabularx}
\end{table*}

Table~\ref{tab:sitl_summary} and Fig.~\ref{fig:route2}(b) summarize Route~2 performance across all 13 bends. All four methods complete the corridor with zero inner-band breaches, yet their transient behaviors differ markedly. FxT-CBF triggers reverse overshoots up to $0.458$~m and local bend $J$ above $7.0~\mathrm{rad/s}^2$. Passive HOCBF keeps $J$ low only by omitting active recovery urgency. Relative to Base-CBLF, Budget-CBLF cuts the first-bend reverse peak by $29.4\%$, shortens first-bend settling to $2.809$~s, and reduces full-route~$J$ while tracking the lowest local bend $J$ across sharp corners. Budget-CBLF limits excessive attitude motion and smooths cornering transients without slowing turn speed.

\subsection{Emergency Recovery and Adversarial Disturbance Tests}

Two ten-trial stress suites isolate urgent boundary recovery and sustained multi-axis allocation: Test~1 varies initial lateral offset $d(0) \in [0.045, 0.720]$~m and outward velocity $v_\perp(0) \in [0.8, 1.4]$~m/s; Test~2 injects a sustained $10$~s outward roll-rate disturbance of $0.20$--$2.00$~rad/s from $d(0) \in [0.54, 0.90]$~m.

\begin{figure}[!t]
  \centering
  \includegraphics[width=0.72\linewidth]{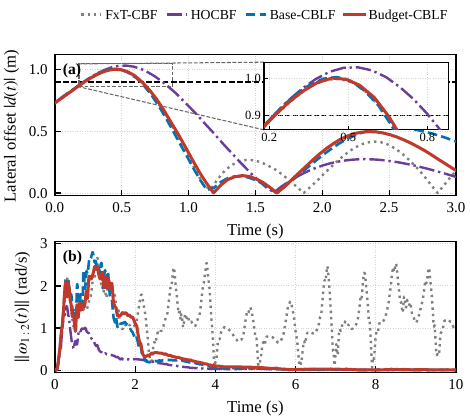}
  \caption{Test~1 representative emergency recovery: (a) lateral offset $|d(t)|$ with zoom around the $W = 0.90$~m inner boundary and (b) measured roll--pitch angular-rate norm $\|\omega_{1:2}(t)\|$.}
  \label{fig:test1}
\end{figure}

In Test~1, all four controllers pass all 10 trials with zero PWM saturation, and Table~\ref{tab:sitl_summary} together with Fig.~\ref{fig:test1} exposes the distinct failure modes of the baselines. In the representative recovery trajectory of Fig.~\ref{fig:test1}(a), passive HOCBF overshoots further and lingers outside the inner safety band $W = 0.90$~m much longer; across all 10 trials, Budget-CBLF reduces total outside-band exposure $t_{>W}$ by $38.1\%$ relative to HOCBF. Meanwhile, Fig.~\ref{fig:test1}(b) shows that FxT-CBF suffers persistent post-recovery angular-rate chattering over $2$--$10$~s, whereas Budget-CBLF damps cleanly after $2.5$~s, lowering 10-trial $\|\omega_{1:2}\|$ RMS by $44.2\%$ and command variation $J$ by $48.5\%$. Compared with Base-CBLF, Budget-CBLF preserves tight lateral containment in Fig.~\ref{fig:test1}(a) while curbing the initial angular-rate peak in Fig.~\ref{fig:test1}(b), reducing 10-trial $t_{>W}$ by $8.1\%$, $\|\omega_{1:2}\|$ RMS by $5.9\%$, and $J$ by $5.7\%$.

\begin{figure}[!t]
  \centering
  \includegraphics[width=0.72\linewidth]{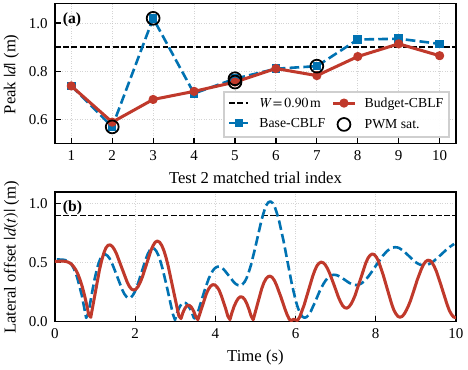}
  \caption{Test~2 comparison: (a) paired peak $|d|$ across 10 trials with PWM-saturation circles and (b) representative $|d(t)|$ trajectory.}
  \label{fig:test2}
\end{figure}

Test~2 stresses sustained competition between lateral recovery, altitude protection, and motor headroom in a matched Base-CBLF versus Budget-CBLF cohort, where both controllers complete all 10 trials. As reported in Table~\ref{tab:sitl_summary} and Fig.~\ref{fig:test2}(a), Base-CBLF breaches $W = 0.90$~m on four trials and saturates motors on four trials, accumulating $1.658$~s outside $W$ and $0.503\%$ PWM saturation. By contrast, Budget-CBLF stays inside $W$ on nine of ten trials, peaking at $0.914$~m on the highest-disturbance trial, and limits saturation to a single trial, cutting worst-case peak $|d|$ by $10.4\%$, outside-band exposure $t_{>W}$ by $81.4\%$, PWM saturation by $80.0\%$, and peak vertical slack $\delta_z$ by $49.5\%$. In the representative trajectory of Fig.~\ref{fig:test2}(b), Base-CBLF breaches $0.90$~m up to $1.020$~m near $t = 5.4$~s under motor saturation, whereas Budget-CBLF remains below $0.683$~m with zero saturation.

\subsection{Budget Mechanism, Theoretical Verification, and Ablation}

\begin{figure}[!t]
  \centering
  \includegraphics[width=0.70\linewidth]{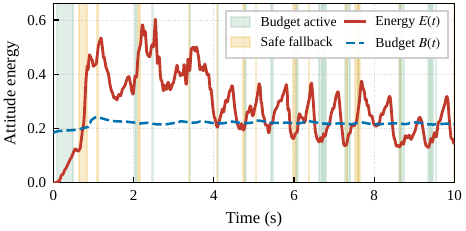}
  \caption{Closed-loop energy $E(t)$ versus budget $B(t)$ in the representative Test~2 trial, with shaded Stage-2 activation and Stage-1 fallback intervals.}
  \label{fig:budget_mech}
\end{figure}

Fig.~\ref{fig:budget_mech} illustrates the closed-loop budget mechanism for the representative Test~2 trial of Fig.~\ref{fig:test2}(b). Under sustained outward roll, $B(t)$ rises rapidly with $R(t)$ and releases slowly via~\eqref{eq:R_filter}, enabling counter-roll while capping rate build-up. Stage~2 regulates $E(t)$ selectively and deterministically falls back to Stage~1 during brief high-energy spikes. Across all 21 formal SITL trials, Stage~2 is active on $691$ steps, falls back on $1{,}072$ steps, and incurs zero primary-slack degradations, consistent with Remark~1.

Three numerical checks further corroborate the theoretical guarantees and complement Fig.~\ref{fig:budget_mech}:
\begin{enumerate}
  \setlength{\itemsep}{0.5pt}\setlength{\parskip}{0pt}
  \item \emph{Duality and Controlled Release:} Over 181 states drawn from random sampling and Test~2, \eqref{eq:dual_Mb} agrees with an LP solver to within $1.78 \times 10^{-15}$ with no violations of Corollary~1. Reducing $\tau_{\mathrm{release}}$ from $1.00$~s to $0.25$~s increases $b$ by up to $0.126$ and renders 62 states hard-incompatible, highlighting the need for~\eqref{eq:R_release}.
  \item \emph{Static Ablation and Sensitivity:} Table~\ref{tab:rk4} summarizes a deterministic offline fourth-order Runge--Kutta (RK4) sweep over all 10 Test~2 conditions. Every budgeted variant lowers $J$ relative to Base-CBLF with zero primary-slack degradation. Removing dynamic headroom raises hard incompatibilities from $590$ to $628$ and the Theorem~2 deficit integral from $2.186$ to $2.238$, whereas Wide lowers them to $555$ and $1.987$, confirming low tuning sensitivity.
  \item \emph{Real-Time Computation:} On Route~2, the full two-stage filter achieves a $0.43$~ms median and $1.49$~ms 99th-percentile solve time within the 100~Hz control loop.
\end{enumerate}

\begin{table}[!t]
\centering
\caption{Test~2 Offline RK4 Budget Sensitivity and Static Ablation}
\label{tab:rk4}
\footnotesize\setlength{\tabcolsep}{2.2pt}
\begin{tabularx}{\linewidth}{Xccccc}
\toprule
Config ($k_a, \tau_{\mathrm{rel}}$) & Incomp.$^{\mathrm{a}}$ & Act./Slack$^{\mathrm{b}}$ & Def. Int.$^{\mathrm{c}}$ & Full $J^{\mathrm{d}}$ & Deg.$^{\mathrm{e}}$ \\
\midrule
Base (no budget) & --- & --- & --- & 8.704 & --- \\
Static (0.00, ---) & 628 & 2180/558 & 2.238 & 8.463 & 0 \\
Tight (0.01, 1.00~s) & 583 & 2086/502 & 2.143 & 8.424 & 0 \\
Nominal (0.02, 1.00~s) & 590 & 1981/520 & 2.186 & 8.544 & 0 \\
Wide (0.04, 1.00~s) & 555 & 1922/475 & 1.987 & 8.502 & 0 \\
Fast (0.02, 0.25~s) & 595 & 2139/513 & 2.159 & 8.547 & 0 \\
\bottomrule
\end{tabularx}
\vspace{2pt}
\parbox{\linewidth}{\scriptsize $^{\mathrm{a}}$Hard-incompatible steps. $^{\mathrm{b}}$Active-budget/positive-slack steps. $^{\mathrm{c}}$Mean Thm.~2 deficit integral. $^{\mathrm{d}}$Command-derivative RMS ($\mathrm{rad/s}^2$). $^{\mathrm{e}}$Primary-slack degradations.}
\end{table}

\section{Conclusion}

We presented a recovery-aware energy-limiting CBF that regulates attitude-and-rate maneuver intensity inside a two-stage quadrotor safety filter. Pairing an asymmetric recovery-demand state with a slack-capped QP preserves primary safety priorities while yielding closed-form compatibility checks, an authority-loss bound, a convex tradeoff frontier, and residual-aware practical invariance guarantees. PX4/AirSim SITL results confirm reliable multi-bend flight, faster containment than HOCBF without FxT-CBF's chattering, and large cuts in peak offset, outside-band exposure, and motor saturation under adversarial roll. Sampled-data recursive feasibility and hardware flight tests remain future work.

\bibliographystyle{IEEEtran}
\bibliography{references}

@article{ames2017cbf,
  author  = {Ames, Aaron D. and Xu, Xiangru and Grizzle, Jessy W. and Tabuada, Paulo},
  title   = {Control Barrier Function Based Quadratic Programs for Safety Critical Systems},
  journal = {IEEE Transactions on Automatic Control},
  volume  = {62},
  number  = {8},
  pages   = {3861--3876},
  year    = {2017},
  doi     = {10.1109/TAC.2016.2638961}
}

@inproceedings{ames2019ecc,
  author    = {Ames, Aaron D. and Coogan, Samuel and Egerstedt, Magnus and Notomista, Gennaro and Sreenath, Koushil and Tabuada, Paulo},
  title     = {Control Barrier Functions: Theory and Applications},
  booktitle = {Proc. 18th European Control Conference (ECC)},
  pages     = {3420--3431},
  year      = {2019},
  doi       = {10.23919/ECC.2019.8796030}
}

@article{xiao2022hocbf,
  author  = {Xiao, Wei and Belta, Calin},
  title   = {High-Order Control Barrier Functions},
  journal = {IEEE Transactions on Automatic Control},
  volume  = {67},
  number  = {7},
  pages   = {3655--3662},
  year    = {2022},
  doi     = {10.1109/TAC.2021.3105491}
}

@article{garg2022lcss,
  author  = {Garg, Kunal and Cosner, Ryan K. and Rosolia, Ugo and Ames, Aaron D. and Panagou, Dimitra},
  title   = {Multi-Rate Control Design Under Input Constraints via Fixed-Time Barrier Functions},
  journal = {IEEE Control Systems Letters},
  volume  = {6},
  pages   = {608--613},
  year    = {2022},
  doi     = {10.1109/LCSYS.2021.3084322}
}

@inproceedings{xu2018icra,
  author    = {Xu, Bin and Sreenath, Koushil},
  title     = {Safe Teleoperation of Dynamic {UAVs} Through Control Barrier Functions},
  booktitle = {Proc. IEEE International Conference on Robotics and Automation (ICRA)},
  pages     = {7848--7855},
  year      = {2018},
  doi       = {10.1109/ICRA.2018.8463194}
}

@inproceedings{khan2020acc,
  author    = {Khan, Mouhyemen and Zafar, Munzir and Chatterjee, Abhijit},
  title     = {Barrier Functions in Cascaded Controller: Safe Quadrotor Control},
  booktitle = {Proc. American Control Conference (ACC)},
  pages     = {1737--1742},
  year      = {2020},
  doi       = {10.23919/ACC45564.2020.9147933}
}

@inproceedings{harms2025icra,
  author    = {Harms, Marvin and Jacquet, Martin and Alexis, Kostas},
  title     = {Safe Quadrotor Navigation Using Composite Control Barrier Functions},
  booktitle = {Proc. IEEE International Conference on Robotics and Automation (ICRA)},
  pages     = {6343--6349},
  year      = {2025},
  doi       = {10.1109/ICRA55743.2025.11127368}
}

@article{kim2025lcss,
  author  = {Kim, Kwang Hak and Diagne, Mamadou and Krsti\'{c}, Miroslav},
  title   = {Constant-Sum High-Order Barrier Functions for Safety Between Parallel Boundaries},
  journal = {IEEE Control Systems Letters},
  volume  = {9},
  pages   = {1447--1452},
  year    = {2025},
  doi     = {10.1109/LCSYS.2025.3583748}
}

@article{isaly2024tac,
  author  = {Isaly, Alexander and Ghanbarpour, M. and Sanfelice, Ricardo G. and Dixon, Warren E.},
  title   = {On the Feasibility and Continuity of Feedback Controllers Defined by Multiple Control Barrier Functions},
  journal = {IEEE Transactions on Automatic Control},
  volume  = {69},
  number  = {11},
  pages   = {7326--7339},
  year    = {2024},
  doi     = {10.1109/TAC.2024.3383069}
}

@article{jiang2026tac,
  author  = {C. Jiang and H. Dai and A. Clark},
  title   = {Verification and Synthesis of Compatible Control Lyapunov and Multiple High-Order Control Barrier Functions},
  journal = {IEEE Transactions on Automatic Control},
  volume  = {71},
  number  = {10},
  pages   = {6744--6759},
  month   = oct,
  year    = {2026}
}

@inproceedings{tan2022cdc,
  author    = {Tan, Xiao and Dimarogonas, Dimos V.},
  title     = {Compatibility Checking of Multiple Control Barrier Functions for Input Constrained Systems},
  booktitle = {Proc. 61st IEEE Conference on Decision and Control (CDC)},
  pages     = {939--944},
  year      = {2022},
  doi       = {10.1109/CDC51059.2022.9992710}
}

@inproceedings{cohen2025cdc,
  author    = {M. H. Cohen and E. Lavretsky and A. D. Ames},
  title     = {Compatibility of Multiple Control Barrier Functions for Constrained Nonlinear Systems},
  booktitle = {Proc. 64th IEEE Conference on Decision and Control (CDC)},
  pages     = {771--778},
  year      = {2025}
}

@article{singletary2022lcss,
  author  = {Singletary, Andrew and Kolathaya, Shishir and Ames, Aaron D.},
  title   = {Safety-Critical Kinematic Control of Robotic Systems},
  journal = {IEEE Control Systems Letters},
  volume  = {6},
  pages   = {139--144},
  year    = {2022},
  doi     = {10.1109/LCSYS.2021.3050609}
}

@article{califano2025ral,
  author  = {Califano, Federico and Logmans, Dani\"{e}l and Roozing, Wesley},
  title   = {Limiting Kinetic Energy Through Control Barrier Functions: Analysis and Experimental Validation},
  journal = {IEEE Robotics and Automation Letters},
  volume  = {10},
  number  = {7},
  pages   = {7595--7602},
  year    = {2025},
  doi     = {10.1109/LRA.2025.3578847}
}

@article{wei2026tac,
  author  = {Y. Wei and Y. Feng and L. Ou and Y. Wang and X. Yu},
  title   = {Explicit Solution of Tunable Input-to-State Safe-Based Controller Under High-Relative-Degree Constraints},
  journal = {IEEE Transactions on Automatic Control},
  volume  = {71},
  number  = {2},
  pages   = {1278--1285},
  year    = {2026}
}

@article{breeden2022lcss,
  author  = {Breeden, Joseph and Garg, Kunal and Panagou, Dimitra},
  title   = {Control Barrier Functions in Sampled-Data Systems},
  journal = {IEEE Control Systems Letters},
  volume  = {6},
  pages   = {367--372},
  year    = {2022},
  doi     = {10.1109/LCSYS.2021.3076127}
}

@article{dong2025tie,
  author  = {J. Dong and S. Wu and R. Liu and X. Liang and B. Lu and Y. Fang},
  title   = {Robust Safety-Critical Control Under Multiple State and Input Constraints: Volume Control Barrier Function Method},
  journal = {IEEE Transactions on Industrial Electronics},
  pages   = {1--12},
  year    = {2025}
}

@book{nocedal2006numopt,
  author    = {Nocedal, Jorge and Wright, Stephen J.},
  title     = {Numerical Optimization},
  edition   = {2nd},
  publisher = {Springer},
  address   = {New York, NY, USA},
  year      = {2006},
  doi       = {10.1007/978-0-387-40065-5}
}

@book{khalil2002nonlinear,
  author    = {Khalil, Hassan K.},
  title     = {Nonlinear Systems},
  edition   = {3rd},
  publisher = {Prentice Hall},
  address   = {Upper Saddle River, NJ, USA},
  year      = {2002}
}

\end{document}